\documentclass[a4paper,11pt]{article}
\usepackage{pos}
\usepackage{booktabs} 
\usepackage{amsmath}  

\title{Future facilities: the Electron-Ion Collider}

\author*[a]{Xuan Li}

\affiliation[a]{Los Alamos National Laboratory,\\
  P. O. Box 1663, Los Alamos, USA}

\emailAdd{xuanli@lanl.gov}

\abstract{The future Electron-Ion Collider (EIC), which has received Critical Decision-3B (CD-3B) approval from the U.S. Department of Energy, is expected to begin operations in the mid-2030s. The EIC will deliver high-luminosity, high-energy electron+proton ($e+p$) and electron+nucleus ($e+A$) collisions, enabling precision studies of fundamental phenomena in Quantum Chromodynamics (QCD). Its broad scientific program will address the three-dimensional structure of nucleons and nuclei, the origin of the proton spin, and the processes of hadronization in different nuclear environments. The EIC project detector: ePIC detector, is being developed in accordance with the project timeline. This contribution will provide an overview of the EIC accelerator and the ePIC detector, including their design, anticipated operation schedule, and the new physics capabilities enabled by this facility.}

\FullConference{
13th International Conference on Hard and Electromagnetic Probes of High-Energy Nuclear Collisions (Hard Probes 2026) \\
21-26 June 2026 \\
Nashville, Tennessee, USA
}

\begin{document}
\maketitle

\section{Introduction}
The Electron-Ion Collider (EIC) will substantially extend the kinematic reach for addressing fundamental questions in high energy and nuclear physics through high-luminosity, high-energy electron+proton ($e+p$) and electron+nucleus ($e+A$) collisions. The EIC will provide unprecedented opportunities to investigate some key questions in Quantum Chromodynamics (QCD), including: 1) mapping the three-dimensional structure of nucleons and nuclei with high precision; 2) elucidating the origin of the proton spin; 3) probing the high-density regime of quarks and gluons in nuclei and searching for the onset of gluon saturation; and 4) understanding how quarks and gluons form visible matter and how hadronization could be modified in nuclear medium \cite{eic_YR}. The EIC project received Critical Decision - 3B (CD-3B) approval from the U.S. Department of Energy Office of Science in early 2026, with operation anticipated to begin in the mid-2030s.

\begin{figure}[htb]
\centering
\includegraphics[width=0.6\textwidth,clip]{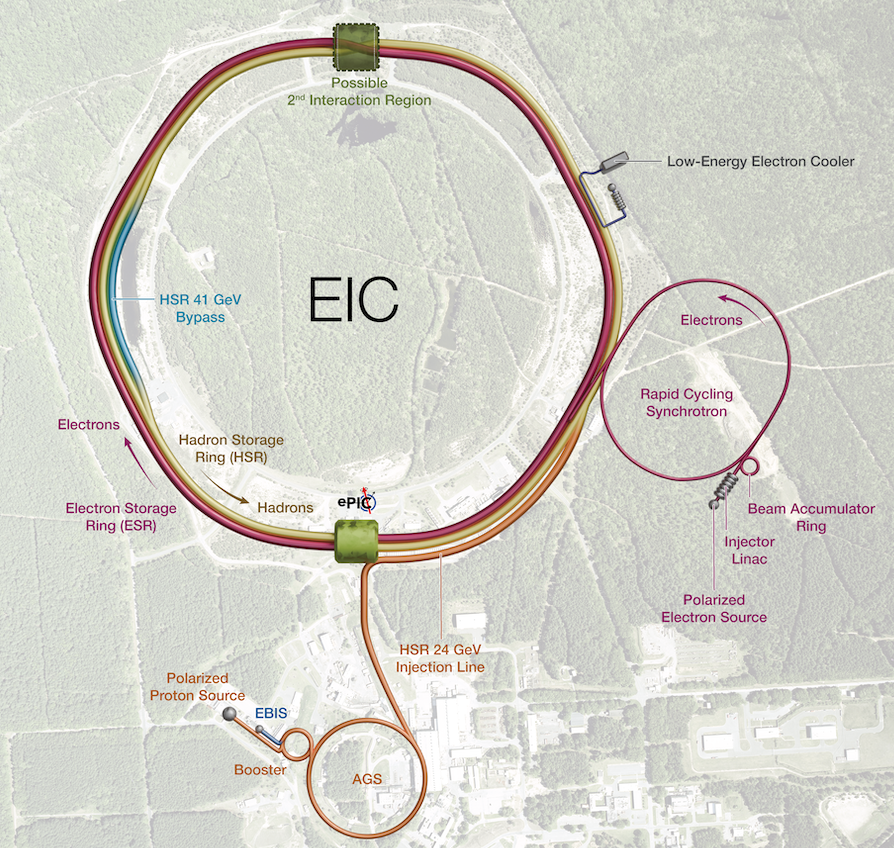}
\caption{Schematic layout of the EIC accelerator complex, designed to accommodate up to two interaction points (IPs). The EIC project detector, ePIC, will be located at the 6 o'clock interaction region, while a potential second EIC detector could be installed at the 12 o'clock interaction region. A new electron storage ring and a rapid-cycling synchrotron will be constructed within the existing Relativistic Heavy Ion Collider (RHIC) complex at Brookhaven National Laboratory.}
\label{fig:eic}       
\end{figure}

The EIC will provide proton and ion beams with energies ranging from 41 GeV, 100 to 275~GeV per nucleon, while the electron beam will operate at energies of 5 and 10~GeV, with a potential upgrade to 18~GeV. The collider is designed to achieve an instantaneous luminosity of approximately $10^{33}-10^{34} cm^{-2}s^{-1}$ with a bunch-crossing interval of 10.2~ns. The accelerator complex can accommodate up to two Interaction Points (IPs), as illustrated in Figure~\ref{fig:eic}. The EIC project detector, ePIC, will be constructed at the 6 o'clock interaction point (IP6). A beam crossing angle of 25~mrad has been incorporated into the IP6 design to mitigate beam-induced backgrounds and facilitate beam separation. The EIC accelerator will not reach full design performance in its early operation. The electron beam energy will be at 9 GeV while allowing 10~nC per bunch during the early operation. The early operation of EIC run plan within the first 6 years is listed in Table~\ref{tab:eic_es_run}. After a series of facility implementation including installing the low energy cooling, 394 MHz crab cavities, 41 GeV bypass and superconducting RF enabling 7 nC per bunch for 10 GeV electron, the EIC operation will reach full capability.

\begin{table}[htbp]
\centering
\caption{EIC early science operation schedule, beam energies, integrated luminosities, and polarization configurations for different collision species.}
\label{tab:eic_es_run}
\begin{tabular}{lcccc}
\toprule
\textbf{Species} & \textbf{\begin{tabular}[c]{@{}c@{}}Beam Energy\\ (GeV)\end{tabular}} & \textbf{\begin{tabular}[c]{@{}c@{}}Integrated\\ Luminosity\end{tabular}} & \textbf{$e$ Polarisation} & \textbf{Hadron Polarisation} \\
\midrule
$e+\text{Ag}$     & $9 \times 115$ & $1.0\text{ fb}^{-1}$ & NO   & N/A \\
$e+\text{D}$     & $9 \times 130$ & $1.5\text{ fb}^{-1}$ & LONG & NO \\
$e+p$             & $9 \times 130$ & $1.0\text{ fb}^{-1}$ & LONG & TRANS and/or LONG \\
$e+p$             & $9 \times 275$ & $2.5\text{ fb}^{-1}$ & LONG & TRANS and/or LONG \\
$e+\text{Au}$     & $9 \times 100$ & $1.0\text{ fb}^{-1}$ & LONG & N/A \\
$e+^{3}\text{He}$ & $9 \times 166$ & $1.5\text{ fb}^{-1}$ & LONG & TRANS and/or LONG \\
\bottomrule
\end{tabular}
\end{table}

\section{ePIC Detector and Readout}
\begin{figure}[htb]
\centering
\includegraphics[width=0.85\textwidth,clip]{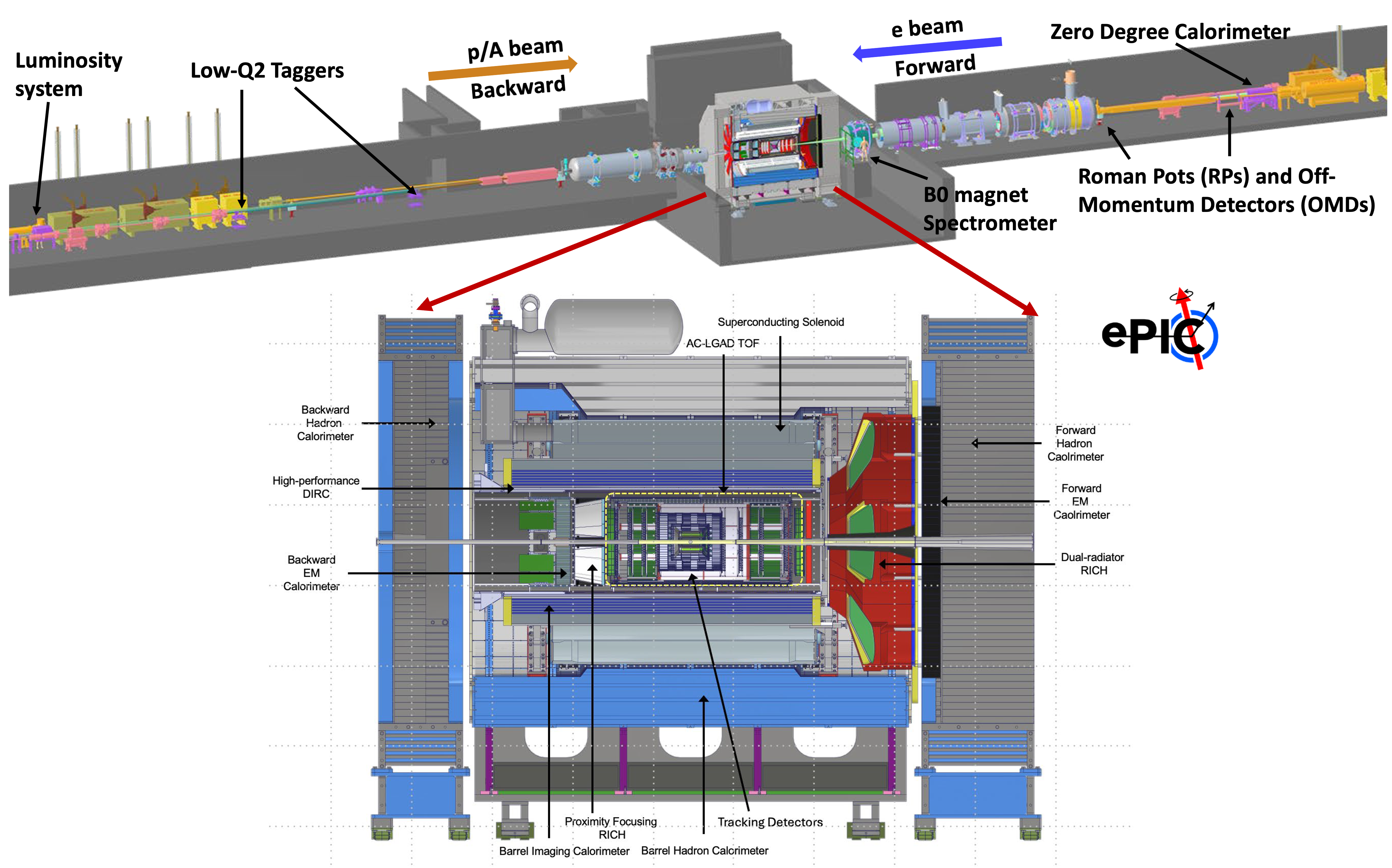}
\caption{Schematics the ePIC detector spanning $\pm$ 40m along the beamline is shown in the top and the side view of the ePIC central detector.}
\label{fig:epic_dec}       
\end{figure}

The ePIC detector comprises 26 subsystems distributed over a region extending approximately $\pm 40$~m from the interaction point, as illustrated in the top panel of Figure~\ref{fig:epic_dec}. The central detector spans approximately 9.5~m along the longitudinal direction and 4.7~m in the vertical direction. Eight state-of-the-art detector technologies will be employed in ePIC, including 65~nm Monolithic Active Pixel Sensors (MAPS)~\cite{65nm_MAPS}, AC-coupled Low-Gain Avalanche Diodes (AC-LGADs)~\cite{ac-lgad}, and High Rate Picosecond Photon Detector (HRPPD)~\cite{hrppd}.

The ePIC central detector \cite{ePIC_esr} integrates optimized vertexing and tracking subsystems, Particle Identification (PID) detector, ElectroMagnetic Calorimeters (EMCal), and Hadronic Calorimeters (HCal) across the barrel, hadron-going (forward), and electron-going (backward) regions (see the bottom panel of Figure~\ref{fig:epic_dec}). A new 1.7~T superconducting solenoid will provide the magnetic field for charged-particle momentum measurements. The central detector provides full azimuthal coverage over a broad pseudorapidity range of approximately $|\eta| \leq 3.5$, enabling precise reconstruction and identification of scattered leptons, hadrons, and jets across the EIC kinematic phase space.

As shown in Figure~\ref{fig:epic_dec}, the central detector is complemented by dedicated far-forward and far-backward detector subsystems that substantially extend the physics capabilities of ePIC. In the far-forward region, the AC-LGAD based B0 tracker, B0 electromagnetic calorimeter, Roman Pot detectors, Off-Momentum detectors, and Zero-Degree Calorimeter (ZDC) will provide essential capabilities for tagging forward-scattered protons, ions, and nuclear fragments, enabling a broad program of diffractive and exclusive measurements. In the far-backward region, the low-$Q^2$ taggers and luminosity detectors will enable measurements of quasi-real photoproduction processes, precision reconstruction of event kinematics, and accurate luminosity determination and monitoring.

\begin{figure}[htb]
\centering
\includegraphics[width=0.95\textwidth,clip]{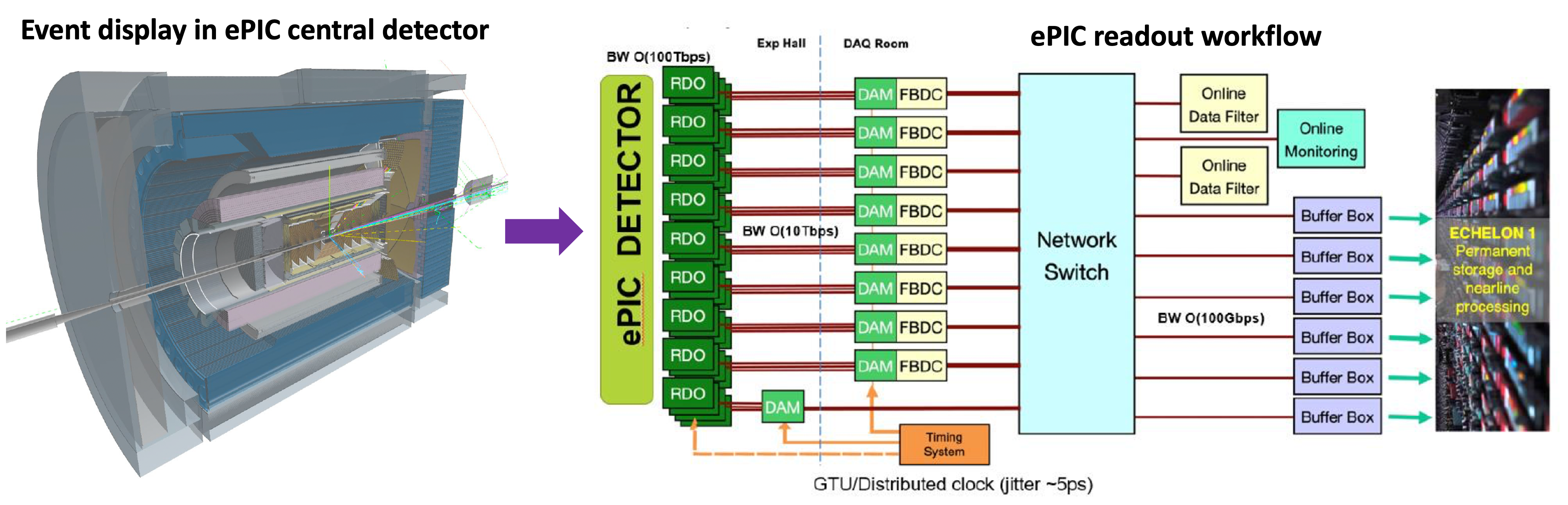}
\caption{Left: Event display of a Deeply Inelastic Scattering (DIS) event in the ePIC central detector from 10$\times$100 GeV $e+p$ collisions. Right: Schematic workflow of the ePIC streaming readout, from detector data acquisition and processing through online filtering and monitoring to permanent data storage.}
\label{fig:epic_RU}       
\end{figure}

The ePIC detector will employ a triggerless streaming readout architecture across all detector subsystems. As shown in Figure~\ref{fig:epic_RU}, the front-end electronics are designed to handle an aggregated data rate exceeding 50~Tbps, with detector data continuously acquired and processed with effectively zero dead time. In addition to conventional data processing approaches, Artificial Intelligence (AI) and Machine Learning (ML) techniques are expected to play an important role throughout the ePIC data pipeline. These techniques can enable efficient online and offline data filtering and event selection, real-time automated calibration and data quality monitoring, and feedback-driven optimization of detector and Data Acquisition (DAQ) performance. The integration of AI/ML with the streaming readout architecture therefore provides opportunities to enhance data processing efficiency, responsiveness, and overall physics performance under the high-rate operating conditions of the EIC.

\section{EIC Physics Highlight}
The EIC will not only extend and complement the kinematic coverage of existing measurements at fixed-target and collider experiments, but also provide unique access to the complete evolution from quarks and gluons to observed hadrons. High-precision inclusive, semi-inclusive and exclusive EIC measurements, even during the early EIC science operation, will yield new insights into nucleon and nuclear parton distribution functions, the origin of the proton spin, the three-dimensional structure of nucleons and nuclei, and the dynamics of parton showers and hadronization in previously little explored kinematic regions \cite{ePIC_esr}.

\begin{figure}[htb]
\centering
\includegraphics[width=0.8\textwidth,clip]{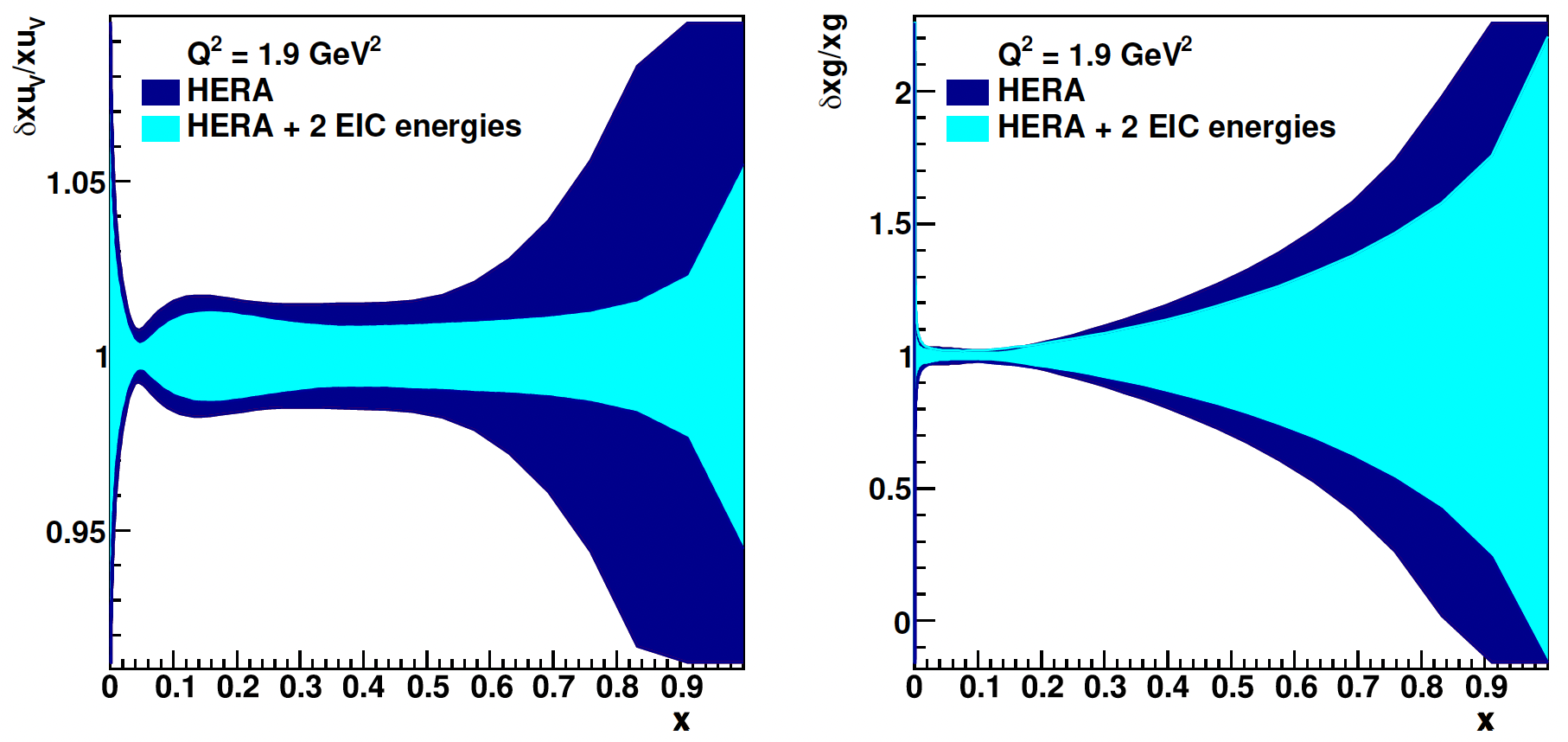}
\caption{Projected uncertainties of up-valence quark (left) and gluon (right) collinear PDFs at $\rm{Q}^{2} = 1.9~\rm{GeV}^{2}$, comparing constraints from HERA data alone (dark blue) with those from HERA data combined with projected EIC measurements at $\sqrt{s} = 72$ and 100~GeV) \cite{ePIC_esr}.}
\label{fig:pdf}     
\end{figure}

\subsection{New Constraints on the Nucleon and Nuclear Structures}
Inclusive Deeply Inelastic Scattering (DIS) process by measuring the kinematics of the incoming and outgoing electron will provide the primary extraction of nucleon and nuclear Parton Distribution Functions (PDFs). By combining measurements of neutral current DIS processes in $e+p$ collisions at different collision energies at the EIC, better constraints on the collinear PDFs will be provided in a broad $x-\rm{Q}^{2}$ kinematic region. Figure~\ref{fig:pdf} shows that incorporating projected inclusive DIS measurements at only two center-of-mass energies, $\sqrt{s} = 72$ and 100~GeV, substantially reduces the uncertainties in the valence-up quark and gluon PDFs across the full Brojen-$x$ range at $\rm{Q}^{2} = 1.9~\rm{GeV}^{2}$.

As the world's first electron+nucleus collider, the EIC will deliver high luminosity $e+A$ collisions over a range of beam energies and nuclear species. Inclusive DIS measurements, complemented by semi-inclusive channels, will enable precision constraints on nuclear PDFs across a broad kinematic region spanning more than three orders of magnitude in both Brojen-$x$ and $\rm{Q}^{2}$ \cite{inclu_pdf, charm_pdf, NSAC_LRP_2023}. At leading order approximation, heavy flavor production in $e+p$ and $e+A$ DIS process is dominated by photon gluon fusion, providing direct sensitivity to the gluon distribution. Consequently, combining charm-tagged and inclusive DIS measurements in $e+A$ collisions will provide unprecedented constraints on the gluon nPDF, especially at high Brojen-$x$ \cite{NSAC_LRP_2023}.

The EIC will be world's first collider capable of colliding polarized electron beams with polarized proton and light-ion beams, providing unprecedented opportunities to unravel the proton spin puzzle. It will enable precision measurements of the inclusive spin asymmetry $A_{1}$, which is approximately given by the ratio of polarized structure function $g_{1}$ to the unpolarized structure function $F_{1}$, over a broad Bjorken-$x$ and $\rm{Q}^{2}$ phase space. Inclusive double-spin asymmetry measurements will further constrain the gluon helicity contributions to the proton spin, particularly in the previously unexplored low-$x$ region \cite{eic_YR}. In addition, a variety of novel observables are being investigated to provide new insights into the orbital angular momentum contributions of quarks and gluons to the proton spin.

\subsection{Nuclear Tomography Through Exclusive and Diffractive Process}
\begin{figure}[htb]
\centering
\includegraphics[width=0.51\textwidth,clip]{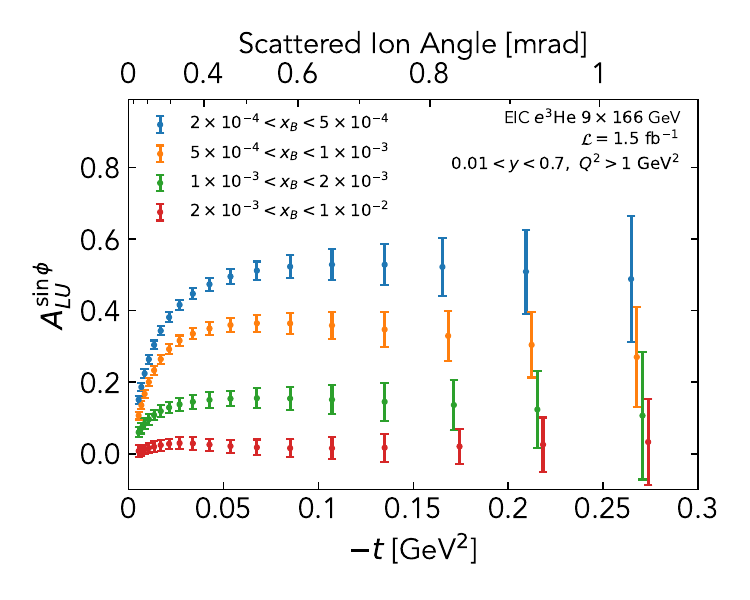}
\includegraphics[width=0.47\textwidth,clip]{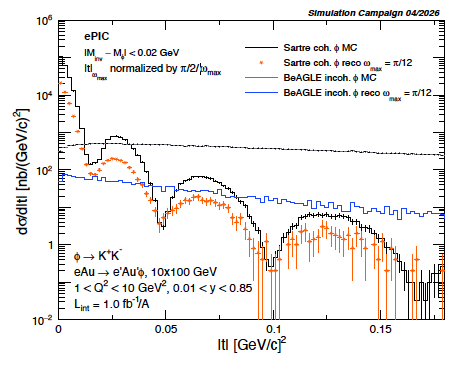}
\caption{Left: Projected lepton beam spin asymmetry for coherent Deeply Virtual Compton Scattering (DVCS) in polarized 9$\times$166 GeV e+$^{3}He$ collisions, assuming an integrated luminosity of 1.5~$fb^{-1}$, corresponding to approximately one year of early EIC operation \cite{nDVCS}. Right: Generator- and reconstruction-level distributions of the projected squared four-momentum transfer variable $|t|$ for coherent and incoherent exclusive $\phi$-meson production in $10\times100$~GeV e+Au collisions \cite{ePIC_esr}. The projection is defined using the momentum-transfer component perpendicular to the electron scattering plane.}
\label{fig:exclusive}
\end{figure}

The extensive far-forward and far-backward acceptance of the ePIC detector at the EIC will provide unique opportunities to constrain quark and gluon Generalized Parton Distributions (GPDs) in nucleons and nuclei through diffractive and exclusive processes, even during early EIC operations, as summarized in Table~\ref{tab:eic_es_run}. In particular, Deeply Virtual Compton Scattering (DVCS) in collisions of polarized electrons with light ions will enable precision studies of nuclear Compton Form Factors (CFFs) in the largely unexplored low Brojen-$x$ and low $Q^{2}$ regions. The left panel of Figure~\ref{fig:exclusive} presents the projected accuracy of the lepton beam spin asymmetry for coherent DVCS in polarized e+$^{3}He$ collisions as a function of the squared four-momentum transfer, $-t$, across four kinematic bins spanning $2\times10^{-4} < x < 1\times 10^{-2}$. These projections highlight the unique potential of polarized light-ion beams at the EIC to pioneer three-dimensional imaging of nuclear structure and explore its connection to nuclear spin degrees of freedom.

Exclusive vector meson production in $e+A$ collisions provides a powerful probe of the transverse spatial distribution and event-by-event fluctuations of gluons in nuclei. Coherent production, in which the nucleus remains intact, is sensitive to the average transverse gluon density profile, while incoherent production, involving nuclear breakup, provides complementary constraints on spatial fluctuations of the gluon density. The right panel of Figure~\ref{fig:exclusive} shows the four-momentum transfer squared dependent diffractive $\phi$-meson production in $10\times100$ GeV $e+\rm{Au}$ collisions. To mitigate the dependence on the momentum resolution of the scattered electron, a projected momentum transfer observable, $|t|$, is constructed using the component perpendicular to the electron scattering plane. Both coherent and incoherent production channels are evaluated at the generation and reconstruction levels. The measured coherent differential cross section as a function of $|t|$ can be used to constrain the transverse gluon density profile of nuclei through a Fourier-Bessel analysis, subject to assumptions about the scattering amplitude and the accessible momentum-transfer range \cite{ePIC_esr}. The broad kinematic reach of the EIC will further enable complementary studies of gluon and quark GPDs in nucleons and nuclei through exclusive vector meson production and other exclusive processes.

\subsection{Jet and Heavy Flavor Production to Access Initial- and Final-State Effects}
Inclusive jet and di-jet measurements at the EIC will provide complementary constraints on initial-state Parton Distribution Functions (PDFs) and final-state QCD dynamics, including parton shower evolution, hadronization, and nuclear medium effects. Next-to-Leading-Order (NLO) calculations matched to parton showers using the POWHEG framework indicate that parton shower effects can significantly modify inclusive jet production in polarized neural-current deep inelastic scattering (DIS), particularly at high $Q^{2}$ \cite{Borsa2024}. Recent calculations of the inclusive jet nuclear modification factor in $e+\rm{Au}$ collisions suggest that final-state medium effects can play a dominant role at low jet transverse momentum ($p_{T}$), while initial-state nuclear PDF effects become increasingly important at higher $p_{T}$~\cite{ReA_jet}. Differential measurements across Bjorken-$x$ and $Q^{2}$ will provide additional sensitivity to these contributions and help disentangle nuclear effects at different stages of jet evolution.

Jet structure measurements in $e+p$ and $e+A$ collisions offer complementary opportunities to investigate parton shower evolution and hadronization dynamics, including the interplay between fragmentation and recombination mechanisms. In particular, transverse energy-energy correlators (EECs) in the Breit frame is expected to be sensitive to both non-perturbative transverse-momentum-dependent parton distributions and hadronization effects, which can modify the shape of the measured correlation distributions~\cite{TEEC}. The angular onset and magnitude of nuclear modifications to normalized jet EEC distributions in $e+A$ collisions are predicted to exhibit a characteristic dependence on the nuclear mass number $A$~\cite{EEC_eA}. 

At leading order, heavy flavor production in $e+p$ and $e+A$ collisions at the EIC is dominated by photon-gluon fusion. Consequently, heavy flavor measurements will provide important constraints on nuclear PDFs, particularly the gluon distributions in the poorly known high- and low-Bjorken-$x$ regions. These measurements will also offer unique opportunities to investigate heavy-quark propagation, parton energy loss, and hadronization process in cold nuclear medium, complementing studies performed at RHIC and the Large Hadron Collider (LHC)~\cite{ReA_charm, ReA_exp1, ReA_exp2}. Precision measurements of heavy-flavor hadrons, heavy-flavor jets, and heavy-flavor hadron within jets will significantly advance our understanding of heavy-quark fragmentation functions and provide new insights into flavor-dependent hadronization mechanisms across a broad kinematic range.

\begin{figure}[htb]
\centering
\includegraphics[width=0.48\textwidth,clip]{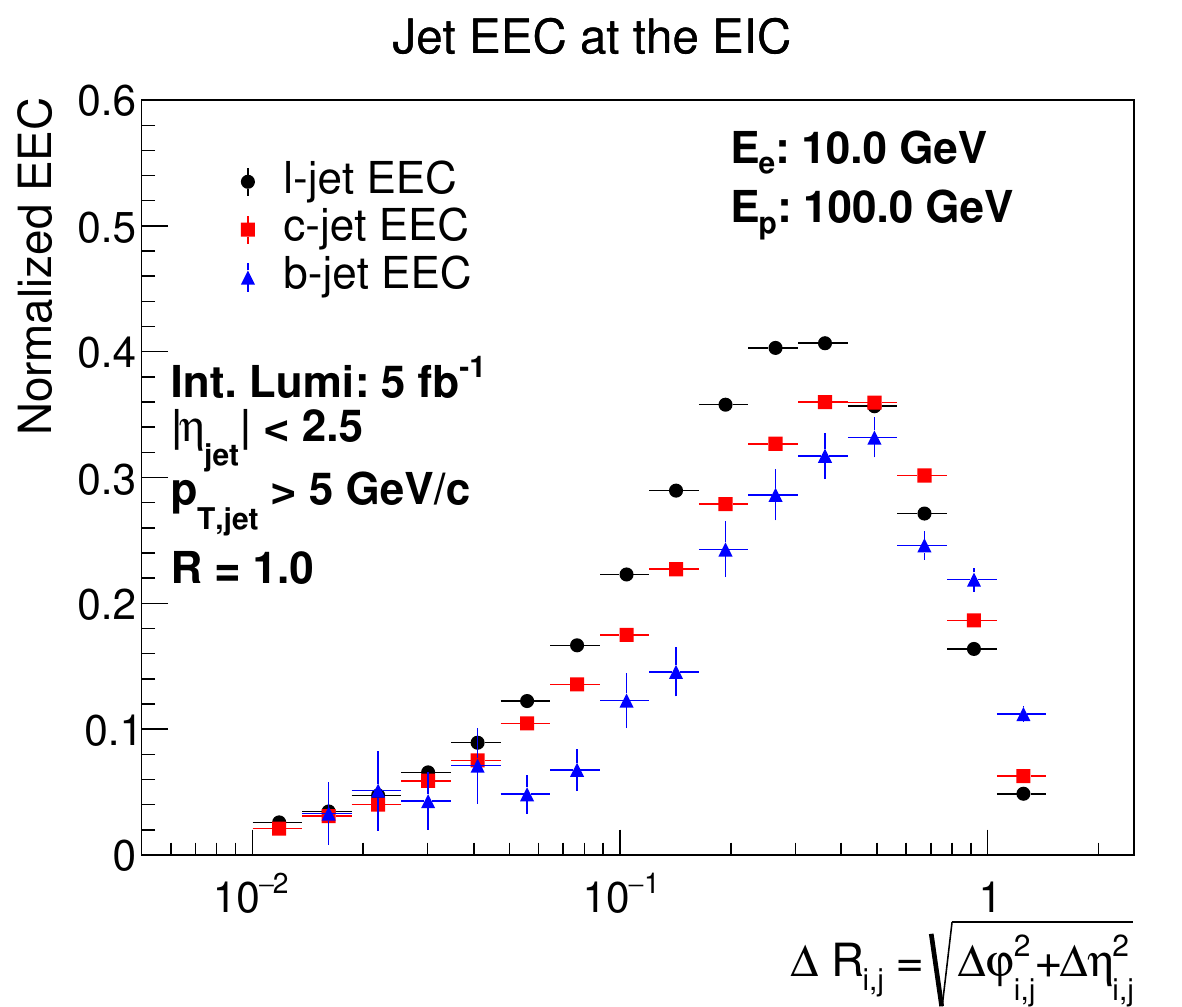}
\includegraphics[width=0.46\textwidth,clip]{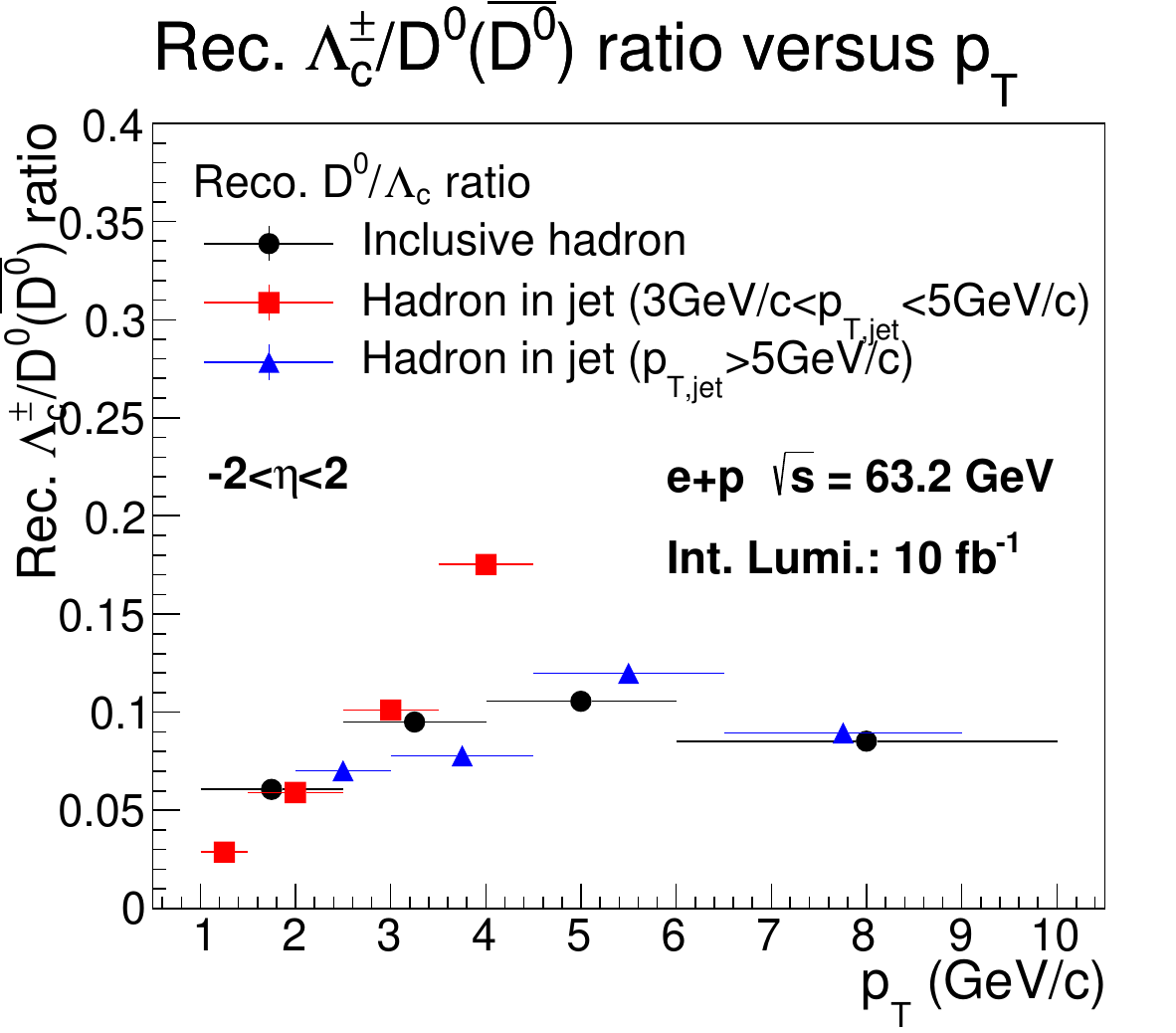}
\caption{Left: Normalized two-point jet EEC distributions for light-flavor (black), charm (red) and bottom (blue) jets in simulated 63.2 GeV $e+p$, incorporating the expected ePIC detector performance. Right: Reconstructed $\Lambda_{c}^{\pm}/D^{0} (\bar{D^{0}})$ yield ratios in simulated 63.2 GeV $e+p$ collisions, comparing inclusive charm-hadron production with charm hadrons reconstructed inside jets \cite{ReA_exp1}.}
\label{fig:HF}
\end{figure}

Beyond inclusive jet reconstruction, charm- and bottom-jets can be identified through displaced secondary vertices associated with heavy-flavor hadron decays. The left panel of Figure~\ref{fig:HF} presents the normalized two-point jet EEC distributions for different jet flavors in simulated $e+p$ collisions at 63.2 GeV, with selections of $p_{T, jet} > 5$ GeV/c and $\eta_{jet} < 2.5$. These distributions exhibit a flavor-dependent hierarchy, reflecting differences in parton shower evolution and hadronization, potentially influenced by heavy-quark mass effects. The right panel of Figure~\ref{fig:HF} shows the reconstructed $\Lambda_{c}^{\pm}/D^{0} (\bar{D^{0}})$ field ratios in the same collision system, comparing inclusively reconstructed charm hadrons with those associated with jets. Differences between these ratios provide insights into the kinematic dependence of charm fragmentation. Together, these open heavy flavor measurements in $e+p$ and $e+A$ collisions will advance our understanding of heavy-quark hadronization, while providing valuable constraints on parton propagation and flavor-dependent energy loss in cold nuclear matter.

\section{Summary and Outlook}
Leveraging state-of-the-art detector technologies for high-precision measurements of leptons, hadrons, and jets, the future EIC will provide unique opportunities for three-dimensional imaging of nucleons and nuclei, unraveling the proton spin structure, and disentangling initial- and final-state nuclear effects across a broad kinematic range. Emerging Super Intelligence (SI) and Machine Learning (ML) techniques are being actively explored to enhance accelerator operations, detector design optimization, real-time data processing, and physics analysis. The EIC will also foster strong synergies with ongoing and future high energy and nuclear physics programs, driving advances in detector instrumentation, computing technologies, and fundamental scientific discoveries.

\end{document}